%% file: neurips_2026.tex
\documentclass{article}

\usepackage[nonanonymous]{neurips_2026}

\usepackage[utf8]{inputenc} 
\usepackage[T1]{fontenc}    
\usepackage{hyperref}       
\usepackage{url}            
\usepackage{booktabs}       
\usepackage{amsfonts}       
\usepackage{nicefrac}       
\usepackage{microtype}      
\usepackage{xcolor}         
\usepackage{amsmath}
\usepackage{graphicx}
\usepackage{subcaption}
\usepackage{multirow}

\title{ContrAst: Factorized Representation \\Learning for Multimodal Astronomical Data}

\workshoptitle{Workshop Title Goes Here}

\author{%
  Radha Mastandrea \\
Enrico Fermi Institute\\
Data Science Institute\\
The University of Chicago \\
Chicago, IL 60637, USA\\
\texttt{rmastand@uchicago.edu} \\
  \And
  Tom Hehir \\
  Institute of Astronomy \\
  Kavli Institute for Cosmology \\
  University of Cambridge \\
  Madingley Road, Cambridge CB3 0HA, UK \\
  \AND
  Carolina Cuesta-Lazaro \\
  Department of Physics\\
  New York University \\
  New York, NY, 10012, USA \\
  \And
  Mariel Pettee \\
  Department of Physics\\
  Data Science Institute\\
  University of Wisconsin--Madison \\
  Madison, WI, 53703, USA \\
}

\begin{document}

\maketitle

\begin{abstract}
    \textsc{ContrAst} is a self-supervised framework for multimodal astronomical survey data that uses information-theoretic principles and astronomy-aware augmentations to factorize the latent space into shared and non-shared components with respect to the input modalities. We demonstrate the potential advantages of the factorized \textsc{ContrAst} embeddings compared to those from the multimodal astrophysics foundation model AION-1 on several downstream tasks using galaxy images \& spectra. For morphology classification, using \textsc{ContrAst} private image embeddings and shared spectrum embeddings improve $k$-NN accuracy over AION-1, while linear probe and MLP performance is comparable. For redshift estimation, using  \textsc{ContrAst} shared image embeddings improves $k$-NN and MLP performance while matching linear probe performance, and the spectrum embeddings match the near-saturated AION-1 baseline. These results suggest that shaping how information is organized across different modalities can make task-relevant information more accessible. More work is needed to understand when using the \textsc{ContrAst} factorized embeddings leads to the greatest performance gains.
\end{abstract}

\input{body}


\appendix

\end{document}

%% file: body.tex




\newcommand{\Radha}[1]{\textbf{[#1 --Radha]}}
\newcommand{\Tom}[1]{\textbf{[#1 --Tom]}}
\DeclareRobustCommand{\Sec}[1]{Sec.~\ref{sec:#1}}
\DeclareRobustCommand{\Secs}[2]{Secs.~\ref{sec:#1} and \ref{sec:#2}}
\DeclareRobustCommand{\App}[1]{App.~\ref{app:#1}}
\DeclareRobustCommand{\Apps}[2]{Apps.~\ref{app:#1} and \ref{app:#2}}
\DeclareRobustCommand{\Tab}[1]{Tab.~\ref{tab:#1}}
\DeclareRobustCommand{\Tabs}[2]{Tabs.~\ref{tab:#1} and \ref{tab:#2}}
\DeclareRobustCommand{\Fig}[1]{Fig.~\ref{fig:#1}}
\DeclareRobustCommand{\Figs}[2]{Figs.~\ref{fig:#1} and \ref{fig:#2}}
\DeclareRobustCommand{\Figss}[3]{Figs.~\ref{fig:#1}, \ref{fig:#2}, and \ref{fig:#3}}
\DeclareRobustCommand{\Eq}[1]{Eq.~(\ref{eq:#1})}
\DeclareRobustCommand{\Eqs}[2]{Eqs.~(\ref{eq:#1}) and (\ref{eq:#2})}
\DeclareRobustCommand{\Reference}[1]{Ref.~\cite{#1}}
\DeclareRobustCommand{\Refs}[1]{Refs.~\cite{#1}}




\section{Introduction}
Large-scale multimodal models have the potential to learn highly useful representations of physics objects by synthesizing multiple heterogeneous data sources. However, best practices for developing such models on many input modalities are still not fully understood. One core assumption in training multimodal foundation models is that downstream tasks should generally benefit from the shared information across all the input modalities. The modalities captured within a detector, however, are often quite diverse in terms of semantic content as well as structure. A given input modality might be critical for some downstream tasks but irrelevant for others. A reorganization of a multimodal embedding space may therefore enable broader downstream use cases by helping to distinguish information that is ``shared" across all modalities from ``private'', i.e. modality-specific, information.

We present \textsc{ContrAst}, a set of contrastive learning strategies for factorizing the embeddings of astrophysics data modalities using information-theoretic principles. We build these methods as additional fine-tuned models on top of a pre-trained astrophysics foundation model embedding, trained using astronomy-aware and denoising contrastive learning objectives. Our results suggest that scientific foundation models may benefit from shaping how the information across modalities is organized in a latent space.

\begin{figure}
    \centering
    \includegraphics[width=\linewidth]{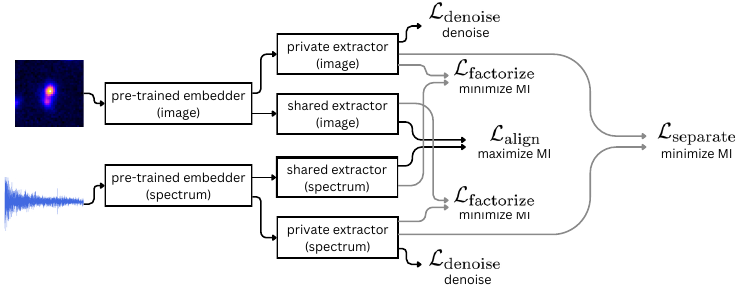}
    \caption{\textbf{\textsc{ContrAst} schematic} as applied to the pre-trained embeddings from the AION-1 model \citep{parker2025aion1omnimodalfoundationmodel}. We include several terms to maximize (black) and minimize (gray) the mutual information (MI) between shared and private embeddings to encourage factorization as well as astronomy-aware augmentations to learn useful single-modality embeddings.}
    \label{fig:schematic}
\end{figure}

\section{Methods}

Given two input modalities $x_{1}$, $x_{2}$, we assume that each modality contains \textit{shared} information ($x^\textrm{shared}$) that we could deduce by looking at either modality, as well as \textit{private} information, ($x_i^{\textrm{private}}$ for $i \in \{1,2\}$) that we could only deduce from that particular modality. We can write $x_{1} = f_1(x^\textrm{shared},x_1^{\textrm{private}})$ and $x_2 = f_2(x^\textrm{shared},x_2^{\textrm{private}})$, where $f$ is some unknowable mixing function. The $x_i$ can be observations (raw data), or they can themselves be some latent representations.

Our goal is to factorize each $x_i$ in a way that facilitates direct access to $x^\textrm{shared}$ and $x_i^{\textrm{private}}$. We do this by defining two extractor networks for each modality: $E_i^{\textrm{shared}}:x_i \rightarrow z_i^{\textrm{shared}} $ and  $E_i^{\textrm{private}}:x_i \rightarrow z_i^{\textrm{private}}$. Two learned embeddings $z_i^{\textrm{shared}}$ and $z_i^{\textrm{private}}$ are therefore constructed for each modality $x_i$. We hypothesize that in an ideal setting, these embeddings should have the following properties: 

\begin{enumerate}
    \item The information content between $x^\textrm{shared}$ and both of the $z_i^{\textrm{shared}}$ should be the same. Their associated learned embeddings should allow us to recover the information shared between modalities.  
    \item The information content between $x_i^{\textrm{private}}$ and  $z_i^{\textrm{private}}$ should be the same for both modalities. The learned private embeddings should allow us to recover the information that is specific to a single modality and useful for a given downstream task.
     \item The mutual information content between $x^\textrm{shared}$ and $z_i^{\textrm{private}}$ should be minimal for both modalities. The private and shared information within a modality should be genuinely different. It is also desirable, but not equivalent, to ask for the mutual information content between $z_1^{\textrm{private}}$ and $z_2^{\textrm{private}}$ to be minimal.

\end{enumerate}

By framing these objectives in terms of maximizing and minimizing mutual information (MI), as shown in \Fig{schematic} and detailed below, we can write down the full \textsc{ContrAst} loss as
$$\mathcal{L}_{\textsc{ContrAst}} = \lambda_1 \mathcal{L}_{\textrm{align}} + \lambda_2 \mathcal{L}_{\textrm{denoise}} + \lambda_{3f} \mathcal{L}_{\textrm{factorize}} + \lambda_{3s} \mathcal{L}_{\textrm{separate}}.$$ 

\paragraph{Objective 1: building shared representations by maximizing mutual information} We first train our extractor networks $E_i^{\textrm{shared}}$ such that the information content between $x^\textrm{shared}$ and $z_i^{\textrm{shared}}$ for $i \in \{1, 2\}$ is the same. We do this by maximizing the MI between $z_1^{\textrm{shared}}$ and $z_2^{\textrm{shared}}$ via the InfoNCE loss \citep{oord2019representationlearningcontrastivepredictive}, which maximizes a lower bound of the true MI. Thus we have $\mathcal{L}_{\textrm{align}} = \textrm{InfoNCE}(z_1^{\textrm{shared}}, z_2^{\textrm{shared}})$, where $z_i^{\textrm{shared}} = E_i^{\textrm{shared}}(x_i)$.  

\paragraph{Objective 2: building useful private representations with astronomy-aware denoising losses}

Next, we train our extractor networks $E_i^{\textrm{private}}$ such that the information content between $x_i^{\textrm{private}}$ and $z_i^{\textrm{private}}$ is the same for both $i$. Not all private information in a modality is desirable, however, such as detector smearing or unwanted artifacts. We can remove this information from the private embeddings by adding contrastive loss terms that maximize the MI between data and \textit{augmented data}, where the augmentations perturb the data in a way that mimics undesirable detector effects. The purpose of these augmentations is to make intra-modality contrastive learning a challenging objective while also tailoring the learned information to what is useful for astronomy datasets. We have $\mathcal{L}_{\textrm{denoise}} = \sum_{i\in\{1,2\}} \textrm{InfoNCE}(z_i^{\textrm{private}}, {z_i}'^{\textrm{private}})$ where $z_i^{\textrm{private}} = E_i^{\textrm{private}}(x_i)$ and ${z_i}'^{\textrm{private}} = E_i^{\textrm{private}}({x_i}')$, where ${x_i}'$ is the augmentation of $x_i$.

\paragraph{Objective 3: building factorized representations by minimizing mutual information}

Within a given modality, we would like minimal MI between $z_i^{\textrm{shared}}$ and $z_i^{\textrm{private}}$, reflecting the hypothesis that $x^\textrm{shared}$ and $x_i^{\textrm{private}}$ are distinct. We use the CLUB loss \citep{cheng2020CLUBcontrastivelogratioupper} to minimize MI. To minimize the MI between the shared and the private latents, we define  $\mathcal{L}_{\textrm{factorize}} = \sum_{(i,j)\in\{(1,2),(2,1)\}} \textrm{CLUB}(z_i^{\textrm{shared}}, z_j^{\textrm{private}})$.\footnote{We find that this cross-modal training leads to more stable representations than a CLUB term between $(z_i^{\textrm{shared}}, z_i^{\textrm{private}})$. } We also enforce that the $z_i^{\textrm{private}}$ be non-redundant with $\mathcal{L}_{\textrm{separate}} =  \textrm{CLUB}(z_1^{\textrm{private}}, z_2^{\textrm{private}})$. Each CLUB loss requires a density estimator for one argument, which we train concurrently. This introduces an adversarial dynamic due to the competing objectives which can be managed in part by tuning the relative loss weights. We use a mixture-of-Gaussians model with a small number of components.

\section{\textsc{ContrAst} illustration with toy data}
\label{sec:gaussian_example}

\begin{figure}[htbp]
    \centering
    \begin{subfigure}{0.48\linewidth}
        \centering
        \includegraphics[width=\linewidth]{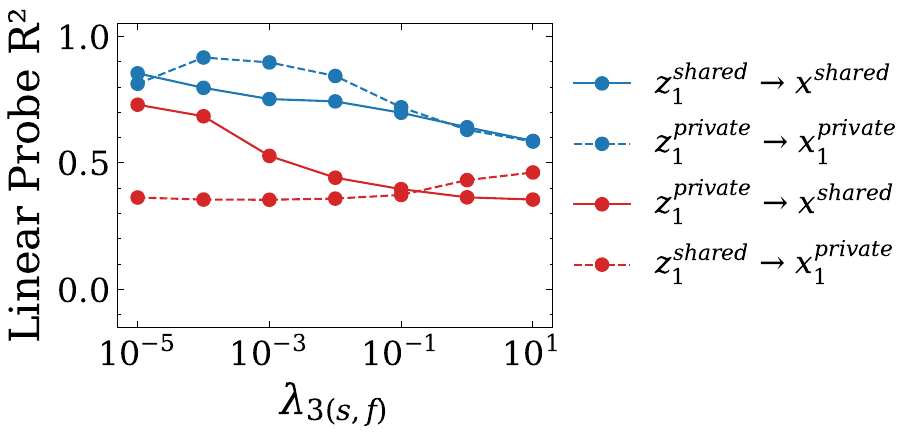}
        \caption{Modality 1 scores}
        \label{fig:linear_probe_scan_a}
    \end{subfigure}
    \hfill
    \begin{subfigure}{0.48\linewidth}
        \centering
        \includegraphics[width=\linewidth]{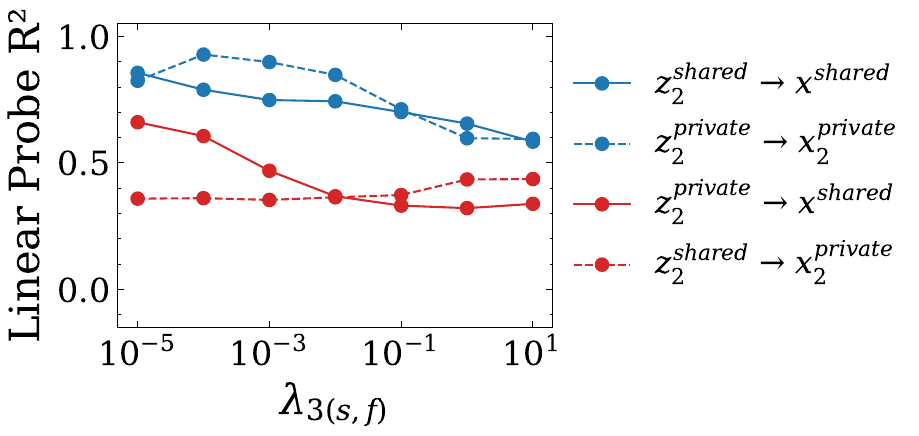}
        \caption{Modality 2 scores}
        \label{fig:linear_probe_scan_toy_3club_mod2}
    \end{subfigure}
    \caption{\textbf{Illustration of \textsc{ContrAst} factorization on toy data.} For a well-factorized model, the blue curves should be high and the red curves should be low. As the factorization strength $\lambda_{3(s,f)}$ increases, the overlap between $x^\textrm{shared}$ and $z^\textrm{private}_i$ decreases, though increasing $\lambda_{3(s,f)}$ can also reduce information overlap between $x^\textrm{shared}$ and $z^\textrm{shared}_i$, and $x^\textrm{private}_i$ and $z^\textrm{private}_i$. Overlap is measured as linear probe $R^2$ for learned latents $z$ predicting truth latents $x$. We use two multi-dimensional Gaussian modalities (see App. \ref{app:training_specifications_toy}).}
    \label{fig:linear_probe_scan}
\end{figure}

To illustrate the factorization behavior of \textsc{ContrAst}, we apply it to a toy dataset with two modalities constructed from 50-dimensional Gaussians. Full details of the datasets and network training are given in \App{training_specifications_toy}. As expected, increasing the strength of the factorization and separation loss terms $\lambda_{3f}$ and $\lambda_{3s}$ reduces the alignment between modality-specific embeddings ($z_i^\textrm{private}$) and information shared across both modalities ($x^\textrm{shared}$), as shown in Fig. \ref{fig:linear_probe_scan} using linear probes to predict the true latents with the learned \textsc{ContrAst} embeddings as inputs.  The \textsc{ContrAst} embeddings also yield good alignment ($R^2>0.75$) between $x^{\textrm{shared}}$ and $z_i^{\textrm{shared}}$ as well as $x^{\textrm{private}}$ and $z_i^{\textrm{private}}$, for $\lambda_3$ values up to $10^{-2}$. For higher values of $\lambda_{3(s,f)}$, these desired alignments decrease, indicating that too-strong factorization can remove genuinely useful information from learned representations. 

\section{Applying \textsc{ContrAst} to astronomical data}

\paragraph{Extractor training data} We consider two modalities: (1) spectra from Data Release 1 of the Dark Energy Spectroscopic Instrument (DESI) main survey \citep{collaborationDataRelease12026} and (2) \textit{grz}-band image cutouts in the southern portion of Data Release 10 of the DESI Legacy Surveys \citep{deyOverviewDESILegacy2019}. These datasets were accessed via the Multimodal Universe (MMU) \citep{angeloudiMultimodalUniverseEnabling2024}, therefore we inherit the same mild selection cuts that were applied in constructing the MMU samples. We cross-match catalog objects in DESI to their nearest neighbor (within $1^{\prime\prime}$) in the Legacy Surveys catalog, resulting in 4,333,141 matches.

\paragraph{Augmentations} Objective 2 requires that we choose noise and detector augmentations to build good-quality private latent spaces. For images, we consider \textit{geometric} (vertical and horizontal flips; rotations), \textit{noise} (addition of Gaussian noise), and \textit{artifact} (reddening; addition of Gaussian smearing according to the detector point spread function; addition of satellite trails) augmentations. For spectra, we consider \textit{artifact} (Gaussian noise according to the detector line spread function) augmentations. We provide more detail on these augmentations in \App{augmentation_details}.

\paragraph{Model} After applying any augmentations, we embed the images and spectra with AION-1 (frozen), a multimodal foundation model for astronomical data \citep{parker2025aion1omnimodalfoundationmodel} and feed the embeddings to trainable extractor networks that produce $z^{\text{shared}}_i$ and $z^{\text{private}}_i$. The architecture is represented in \Fig{schematic}, and further details related to training and the extractor networks are given in \App{training_specifications_astro}.



\paragraph{Downstream task results} We assess the performance of $z_i^{\textrm{shared}}$ and $z_i^{\textrm{private}}$ on two downstream tasks, galaxy morphology classification and redshift estimation. For each task, we consider a lightweight $k$-NN to gauge local geometric structure, a linear probe to gauge linear structure, and an MLP to gauge nonlinear structure. Details of the downstream task datasets and networks are given in \App{ds_task_data} and \App{ds_task_networks}. All results are shown in Tab. ~\ref{tab:downstream-results}.

Morphology describes a galaxy's visual structure (e.g. whether it appears smooth or has spiral arms) and is determined directly from imaging. Spectra constrain it indirectly, through correlations between morphology and a galaxy's stellar populations and star-formation activity. We therefore expect this task to be image-dominated, with most performance deriving from information private to the image modality, and any spectrum-based performance deriving from information shared with the image.

Considering the image modality: using \textsc{ContrAst} $z^\textrm{private}_\textrm{image}$ outperforms the AION-1 baseline for the $k$-NN task and matches the baseline for the linear probe and MLP tasks (within errors).\footnote{We report an accuracy of 72\% for the MLP task for AION-1, while \cite{parker2025aion1omnimodalfoundationmodel} lists 84\%. We have confirmed that this is because AION-1 was trained on \textit{griz} bands, but we only use \textit{grz} as our image augmentations (see \App{augmentation_details}) are only defined for those 3 bands. Thus, neither model can access \textit{i}-band information that could have informed morphology classification. Providing only \textit{grz} bands is also technically out-of-distribution for the multimodal AION-1 embedder, though not for the AION-1 image tokenizer.} Considering the spectrum modality: using the \textsc{ContrAst} $z^\textrm{shared}_\textrm{spectrum}$ outperforms the AION-1 baseline for the $k$-NN task and is compatible with the baseline for the linear probe and MLP tasks. These results align with our hypotheses that not only is the image modality more useful for morphology classification than the spectrum modality in general, but also that using the information redundant with the image but drawn from the spectrum modality can make this task easier. The fact that the performance gains over AION-1 are largest for the $k$-NN task for both modalities suggests that \textsc{ContrAst} has factorized the relevant information, making it more easily accessible from local structure.


Redshift measures how much a galaxy's light has been stretched by cosmic expansion and is a proxy for its distance. It can be determined precisely from a spectrum by measuring the displacement of spectral lines, whereas images constrain it indirectly through their broadband photometry (with some contributions from morphological information such as apparent size). Since this photometry is effectively a low-resolution sampling of the spectrum, we expect this task to be spectrum-dominated, with most of the image-based performance deriving from information shared with the spectrum. 

Considering the image modality: using the \textsc{ContrAst} $z^\textrm{shared}_\textrm{image}$ outperforms the AION-1 baseline for the $k$-NN and MLP tasks and edges out the baseline for the linear probe task. Considering the spectrum modality: while the AION-1 spectrum performance is essentially saturated, we can just about reach it by using the \textsc{ContrAst} $z^\textrm{shared}_\textrm{spectrum}$ embeddings for the $k$-NN and MLP tasks, and barely edge out the baseline for the linear probe task. These results indicate that redshift is a spectrum-dominant observable, but in the image space, factorizing the information allows us to improve upon the AION-1 baseline by making more available the information that is explicitly shared with the spectrum. The performance gains are largest for the $k$-NN image space task, which again supports \textsc{ContrAst} information being more readily accessible.

\begin{table}[t]
\centering
\scriptsize
\setlength{\tabcolsep}{3pt}
\begin{tabular}{ccccccccc}
\toprule
& & & \multicolumn{3}{c}{Morphology (accuracy)} & \multicolumn{3}{c}{Redshift ($R^2$)} \\
\cmidrule(lr){4-6} \cmidrule(lr){7-9}
Dataset & Model & Representation & $k$-NN & Linear probe & MLP & $k$-NN & Linear probe & MLP \\
\midrule
\multirow{4}{*}{\shortstack{Legacy Survey\\Image}}
& AION-1 & $x_\textrm{image}$
& $0.58$ & $\mathbf{0.73}$ & $\mathbf{0.72 \pm 5{\times}10^{-3}}$ & $0.73$ & $0.78$ & $0.77 \pm 3{\times}10^{-3}$ \\
\cmidrule(l){2-9}
& \multirow{3}{*}{\textsc{ContrAst}} & private
& $\mathbf{0.64}$ & $0.70$ & $0.69 \pm 7{\times}10^{-3}$ & $0.71$ & $0.73$ & $0.76 \pm 1{\times}10^{-3}$ \\
& & shared 
& $0.51$ & $0.63$ & $0.63 \pm 4{\times}10^{-3}$ & $\mathbf{0.78}$ & $\mathbf{0.79}$ & $\mathbf{0.80 \pm 8{\times}10^{-4}}$ \\
& & [shared, private]
& $0.62$ & $\mathbf{0.73}$ & $0.71 \pm 7{\times}10^{-3}$ & $\mathbf{0.78}$ & $\mathbf{0.79}$ & $\mathbf{0.80 \pm 8{\times}10^{-4}}$ \\
\midrule
\multirow{4}{*}{\shortstack{DESI\\Spectrum}}
& AION-1 & $x_\textrm{spectrum}$
& $0.33$ & $0.38$ & $0.36 \pm 1{\times}10^{-2}$ & $\mathbf{0.99}$ & $0.96$ & $\mathbf{0.98 \pm 5{\times}10^{-4}}$ \\
\cmidrule(l){2-9}
& \multirow{3}{*}{\textsc{ContrAst}} & private
& $0.33$ & $0.32$ & $0.35 \pm 4{\times}10^{-3}$ & $0.95$ & $0.77$ & $0.95 \pm 7{\times}10^{-4}$ \\
& & shared 
& $\mathbf{0.37}$ & $\mathbf{0.39}$ & $\mathbf{0.37 \pm 1{\times}10^{-2}}$ & $0.98$ & $\mathbf{0.97}$ & $\mathbf{0.98 \pm 4{\times}10^{-4}}$ \\
& & [shared, private] 
& $\mathbf{0.37}$ & $0.33$ & $\mathbf{0.37 \pm 8{\times}10^{-3}}$ & $0.98$ & $\mathbf{0.97}$ & $\mathbf{0.98 \pm 6{\times}10^{-4}}$ \\
\bottomrule
\end{tabular}\\[.2cm]
\caption{Downstream results for galaxy morphology classification (accuracy) and redshift regression (coefficient of determination $R^2$). Error bars are the standard deviation of 10 networks with different random seeds; $k$-NN and linear probe are deterministic. $[z^{\textrm{shared}}, z^{\textrm{private}}]$ indicates concatenated embeddings. Larger is better (1 is best); bold marks the best result per column within each dataset.}
\label{tab:downstream-results}
\end{table}

\section{Related work}
Recent research in machine learning indicates that attempting to separate modality-specific information from information shared across two or more modalities can be helpful in improving downstream performance. Our work resembles the approach of \cite{wang2025informationcriterioncontrolleddisentanglement}, which also defines shared and private latent spaces for each modality that are defined through alignment and disalignment losses. 
However, \cite{wang2025informationcriterioncontrolleddisentanglement} generate these latent spaces stochastically in a 2-phase process (first learning shared, then private information), where the latent spaces are sampled from a von Mises distribution. This allows them to bypass the CLUB loss at the expense of determinism. In addition, the noise augmentations of \cite{wang2025informationcriterioncontrolleddisentanglement} are more generic and not motivated by the specific datasets that they use, while \textsc{ContrAst} uses augmentations constructed for the specific image and spectrum astrophysics modalities. Most existing foundation models for astrophysics (including \cite{mishrasharma2024paperclipassociatingastronomicalobservations, zhang2024mavenmultimodalfoundationmodel,rizhko2024astrom3selfsupervisedmultimodalmodel,kamai2025machinelearninginferencestellarproperties,parker2025aion1omnimodalfoundationmodel}) do not distinguish between private and shared information. \citet{audenaert2025causalfoundationmodelsdisentangling} and \citet{mercaderperez2026learningwhatsrealdisentangling} also reorganize latent spaces using contrastive and generative objectives respectively, but instead factorize into physics vs. instrument components.

\section{Conclusions and future work}

\textsc{ContrAst} is a new framework for training or fine-tuning multimodal astronomical foundation models that helps to separate private and shared information across modalities. We investigated the ability of \textsc{ContrAst} to factorize this information on astronomical data. We showed that $k$-NN galaxy morphology classification for both images and spectra can improve upon the AION-1 baseline by exploiting image-based information, and that $k$-NN and MLP redshift estimation using images can be improved upon by exploiting shared information. Not all tasks that we considered were strictly improved upon by using the \textsc{ContrAst} embeddings, and so future work is necessary to understand this further. Potential directions include optimizing the \textsc{ContrAst} extractor architectures and testing out the learned latent representations on other downstream tasks such as physical and instrument property estimation and retrieval tasks (e.g. spirals, mergers, lenses). We also plan to investigate the interpretability that \textsc{ContrAst} affords by performing ablation studies on the CLUB losses and augmentations and generating images \& spectra conditioned on the learned latent spaces to probe the nature of the information contained in the private and shared latent spaces. Other future work involves extending to additional modalities and scientific domains.

\clearpage
\section*{Description of Generative AI Usage}

No AI was used in the ideation or literature search stages. Claude was used for help with coding, debugging, constructing plots and tables, and manuscript editing for spelling, grammar, and clarity.

\section*{Acknowledgements}

The authors thank Polymathic AI, the Simons Institute, and the Flatiron Institute for their support throughout the completion of this work.  The authors would additionally like to thank Miles Cranmer for his support and valuable discussions.

This research used resources of the National Energy Research Scientific Computing Center (NERSC), a Department of Energy User Facility using NERSC award HEP-ERCAP 0037170.
RM is supported by the AI in Science Fellowship, a program of
Schmidt Sciences. MP is supported by the U.S. Department of Energy (DOE) under contract DE-SC0026809.

\bibliographystyle{plainnat}
\bibliography{bib,tom-bib}

\clearpage
\appendix

\section{Data description and extractor network training specifications for toy example}
\label{app:training_specifications_toy} 
We use the same toy as in \cite{wang2025informationcriterioncontrolleddisentanglement}. For our observations, we generate 50-d vectors $x^\textrm{shared}$, $x_1^{\textrm{private}}$, and $x_2^{\textrm{private}}$ from a normal distribution $\mathcal{N}(0_{50}, 0.5\mathbb{I}_{50})$. We define ``transformation weights" $T_1$ and $T_2$ sampled from Unif(-1,1). We then define $x_1 = T_1*[x^\textrm{shared}, x_1^{\textrm{private}}]$ and  $x_2 = T_2*[x^\textrm{shared}, x_2^{\textrm{private}}]$. Thus our observations are 100-d vectors. For the noise augmentations for Objective 2, we perturb the observations $x_1$ and $x_2$ with random noise drawn from $\mathcal{N}(0_{100}, 0.01\mathbb{I}_{100})$.

All networks are implemented in \textsc{PyTorch} \cite{pytorch}  and optimized with AdamW \cite{kingma2017adam}. For the extractor networks, we use a cross-attention aggregator with 4 heads and a single transformer block with a final embedding dimension of 100. For the density estimator network, we use a mixture-of-Gaussians model with 5 components, implemented with \texttt{zuko} \cite{rozet2022zuko}. We fix the loss weights $\lambda_1 = \lambda_2 = 1$. When we train with nonzero weights for the CLUB losses, we alternate the extractor networks for 1 step and the CLUB networks for 3 steps. The extractor network optimizers have a learning rate of $10^{-4}$ and a weight decay of $10^{-2}$. The CLUB network optimizers have a learning rate of $10^{-4}$ and a weight decay of $10^{-4}$. We train for 10,000 extractor network steps with a linear warmup of 500 steps and cosine annealing for the remaining steps. We use a batch size of 512.

\section{Single-modality augmentations}
\label{app:augmentation_details}
For the image modality, we apply random augmentations in the following order with the given probabilities: galactic reddening (extinction) ($p = 0.75$), geometric random horizontal flips ($p = 0.5$), geometric random vertical flips ($p = 0.5$), geometric random rotations with angle $\theta \in [0, 2\pi)$ ($p = 1$), band-dependent Gaussian blurring ($p = 0.75$), band-dependent Gaussian noise ($p = 0.75$), and random removal of a diagonal stripe of pixels meant to simulate a satellite trail ($p = 0.75$). The reddening, band-dependent blurring, and band-dependent noise augmentations are copied from \cite{stein2021selfsupervisedsimilaritysearchlarge}.

For the spectrum modality augmentations, we add Gaussian noise with variance governed by the detector line spread function.

\section{Extractor network training specifications for astronomical example}
\label{app:training_specifications_astro} 

For the shared and private extractor networks $E_i^{\textrm{shared}}$ and $E_i^{\textrm{private}}$, we use a single transformer block followed by a perceiver-style cross-attention pooling layer \citep{jaeglePerceiverIOGeneral2022} yielding embeddings with dimension 384 (which gives the dimensionalities of $z_i^{\textrm{shared}}$ and $z_i^{\textrm{private}}$). For the density estimator network, we use a Mixture-of-Gaussians model with 25 components implemented with \texttt{zuko} \citep{rozet2022zuko}. We train for 60k steps with a batch size of 256, training the extractors every fourth step and the CLUB density estimators for all other steps. We use a train-validation split of 85-15 and a learning rate of $10^{-4}$ for both the extractor and CLUB networks. To mitigate the adversarial nature of the CLUB losses, we clamp the losses to the range (0, 100). This prevents large gradient updates to either the density estimator networks or the extractor networks that would derail training. All extractor networks share an optimizer (AdamW \citep{kingma2017adam} with a weight decay of $10^{-2}$), and the 3 CLUB networks have their own optimizers (all AdamW with weight decays of $10^{-4}$). We use $\lambda_1 = \lambda_2 = 1$ and $\lambda_{3f} = \lambda_{3s} = 0.1$; the ratios of these loss weights were found to give stable training that minimized both the extractor and density estimator losses. All networks are implemented with \textsc{PyTorch} \citep{pytorch}.

\section{Datasets for the downstream tasks}
\label{app:ds_task_data} 

The datasets for both downstream tasks use the MMU images (Legacy Survey) and spectra (DESI), but the labels come from different sources. We cross-match the labels to the MMU Legacy Survey and DESI datasets separately. The label datasets are overlapping, but not 1-to-1, with the MMU datasets, which is why our downstream task datasets are smaller and why the image and spectrum set sizes differ.

\paragraph{Morphology classification tasks} We use the Galaxy10 dataset\footnote{\url{https://github.com/henrysky/astroNN}}, which curates the detailed morphological classifications from Galaxy Zoo 2 and Galaxy Zoo DECaLS into 10 mutually exclusive classes (e.g. smooth, barred spiral, edge-on, merging) \citep{leungDeepLearningMultielement2019, willettGalaxyZoo22013, walmsleyGalaxyZooDECaLS2022}; we refer the reader to \citet{walmsleyGalaxyZooDECaLS2022} for a full description of the morphological classes and labeling procedure. Cross-matching Galaxy10 with Legacy Survey south imaging and DESI DR1 spectra yields 8,103 labeled images and 4,547 labeled spectra. We split both into 80-10-10 chunks as train, validation, and test sets. 

\paragraph{Redshift regression task}

We use redshifts from the PROVABGS catalog \citep{Hahn_2023}. Cross-matching PROVABGS with Legacy Survey south imaging and DESI DR1 spectra yields 68,966 labeled images and 139,898 labeled spectra. We split both into 80-10-10 chunks as train, validation, and test sets.

\section{Network specifications for the downstream tasks}
\label{app:ds_task_networks}

\paragraph{Morphology classification tasks} For the $k$-NN classifier we use $k=10$ implemented with
\texttt{scikit-learn}'s \texttt{KNeighborsClassifier}. Only the train and test sets are used. The classifier is
deterministic, so we do not provide errorbars. For the linear probe classifier, we use \texttt{scikit-learn}'s \texttt{LogisticRegression} with $L_2$ regularization
at $C = 1.0$ for at most $2000$ iterations and with a tolerance of $10^{-3}$. Like the $k$-NN task, linear probe is deterministic and so we do not provide errorbars. For the MLP classifier, we follow the architecture in \cite{parker2025aion1omnimodalfoundationmodel}: we use a single layer of 256 hidden features with GELU activations and a dropout of $p = 0.1$. We train with the cross-entropy loss. We optimize with AdamW \cite{kingma2017adam} using a learning rate of $10^{-3}$, a weight decay of $10^{-2}$, a batch size of $128$, and training for 200 epochs. We use the model with the lowest validation loss for evaluation. We report the mean test accuracy, with errorbars from 10 different instantiations of the MLP. 

\paragraph{Redshift regression tasks} For the $k$-NN regressor we use $k=10$ implemented with
\texttt{scikit-learn}'s \texttt{KNeighborsRegressor}. Only the train and test sets are used. The regressor is
deterministic, so we do not provide errorbars. For the linear probe regressor, we use \texttt{scikit-learn}'s \texttt{Ridge}, i.e.\ linear least squares with $L_2$ regularization of strength $\alpha = 1.0$. Like the $k$-NN task, linear probe is deterministic and so we do not provide errorbars. For the MLP regressor, we once again follow the architecture from \cite{parker2025aion1omnimodalfoundationmodel}: we use a MLP with a single layer of 256 hidden features with GELU activations and a dropout of $p = 0.1$ and an identity output activation. We train with the MSE loss. We optimize with AdamW  \cite{kingma2017adam} with a learning rate of $10^{-3}$ decayed by a factor $0.75$ at the end of each epoch, training for up to 5 epochs. We use a batch size of 128. We use the model with the lowest validation loss for evaluation. We report the mean coefficient of determination $R^2$, with errorbars from 10 different instantiations of the MLP.